\documentclass[10pt,letterpaper,twocolumn]{article}
\usepackage[T1]{fontenc}
\usepackage{newtxtext}
\usepackage[varqu,varl,scaled=0.95]{zi4}
\usepackage{amsmath,amssymb}
\usepackage{newtxmath}
\usepackage[letterpaper,margin=0.75in]{geometry}
\usepackage{microtype}
\usepackage{booktabs,array,tabularx}
\usepackage{xcolor}
\usepackage{graphicx}
\usepackage{tikz}
\usetikzlibrary{arrows.meta,positioning}
\usepackage{pgfplots}
\pgfplotsset{compat=1.18}
\usepackage{listings}
\usepackage{fancyhdr}
\usepackage[font=small,labelfont=bf,labelsep=period,skip=5pt]{caption}
\usepackage{titlesec}
\usepackage{url}
\definecolor{ink}{HTML}{214E70}
\definecolor{accent}{HTML}{B85C38}
\definecolor{pale}{HTML}{F3F5F7}
\usepackage[colorlinks=true,linkcolor=ink,citecolor=ink,urlcolor=ink]{hyperref}
\usepackage{hyperxmp}
\hypersetup{
  keeppdfinfo,
  pdflang={en-US},
  pdfmetalang={en-US},
  pdfdisplaydoctitle=true,
  bookmarksnumbered=true,
  bookmarksopen=true,
  bookmarksopenlevel=1,
  pdfpagemode=UseOutlines,
  pdfstartview=FitH,
  pdftype={Text},
  pdfpublisher={Arhythmetic Units},
  pdfurl={https://arhythmetic-units.com/research/coopfft/},
  pdfcontacturl={https://orcid.org/0000-0002-5703-4696},
  pdfcontactemail={arhythmetic.units@gmail.com},
  pdftitle={CoopFFT: Bounded-Work Scheduling for FFT-Based Spectral Analysis in Real-Time Audio},
  pdfauthor={Christian Kauten},
  pdfsubject={Conference-length preprint on distributing FFT-based analysis across audio samples},
  pdfkeywords={CoopFFT, FFT, spectral analysis, cooperative scheduling, real-time audio, VCV Rack}
}
\titleformat{\section}{\large\bfseries\raggedright}{\thesection}{0.6em}{}
\titleformat{\subsection}{\normalsize\bfseries\raggedright}{\thesubsection}{0.6em}{}
\titlespacing*{\section}{0pt}{2.2ex plus 0.5ex minus 0.2ex}{1ex}
\titlespacing*{\subsection}{0pt}{1.7ex plus 0.4ex minus 0.2ex}{0.7ex}
\newcommand{\code}[1]{\texttt{#1}}
\newcommand{\ceil}[1]{\left\lceil #1\right\rceil}
\newcommand{\floor}[1]{\left\lfloor #1\right\rfloor}
\newcommand{\StudyBatchCost}{68.3}
\newcommand{\StudyBatchPeak}{52.2}
\newcommand{\StudyCoopBatchX}{68.3}
\newcommand{\StudyCoopBatchY}{52.2}
\newcommand{\StudyCoopScheduledX}{80.3}
\newcommand{\StudyCoopScheduledY}{6.67}
\newcommand{\StudyCoreCost}{80.3}
\newcommand{\StudyCorePeak}{6.67}

\newcommand{\StudyFftwBatchX}{41.3}
\newcommand{\StudyFftwBatchY}{21.8}
\newcommand{\StudyFftwScheduledX}{46.6}
\newcommand{\StudyFftwScheduledY}{12.5}
\newcommand{\StudyFullAge}{4.98}
\newcommand{\StudyFullBurst}{68.6}
\newcommand{\StudyHalfAge}{2.48}
\newcommand{\StudyHalfBurst}{95.4}
\newcommand{\StudyHorizonFullCost}{589}
\newcommand{\StudyHorizonFullPeak}{68.6}

\newcommand{\StudyHorizonQuarterPeak}{121}

\newcommand{\StudyHostBatchCost}{1730}
\newcommand{\StudyHostBatchMedian}{890}

\newcommand{\StudyHostBatchPeak}{890}
\newcommand{\StudyHostBatchTail}{1098}
\newcommand{\StudyHostBatchUpper}{982}

\newcommand{\StudyHostCoreCost}{2300}
\newcommand{\StudyHostCoreMedian}{201}

\newcommand{\StudyHostCorePeak}{201}
\newcommand{\StudyHostCoreTail}{572}
\newcommand{\StudyHostCoreUpper}{320}

\newcommand{\StudyHostHybridCost}{2040}
\newcommand{\StudyHostHybridMedian}{423}

\newcommand{\StudyHostHybridPeak}{423}
\newcommand{\StudyHostHybridTail}{835}
\newcommand{\StudyHostHybridUpper}{500}

\newcommand{\StudyHostManyBatchPeak}{261}

\newcommand{\StudyHostManyCorePeak}{144}

\newcommand{\StudyHostStaggerBatchPeak}{171}
\newcommand{\StudyImmediateAge}{0}
\newcommand{\StudyImmediateBurst}{125}

\newcommand{\StudyModuleBothPeak}{1220}

\newcommand{\StudyModuleDefaultPeak}{41.6}

\newcommand{\StudyModuleExtremePeak}{997}
\newcommand{\StudyPffftBatchCost}{41.3}
\newcommand{\StudyPffftBatchPeak}{13.7}
\newcommand{\StudyPffftBatchX}{41.3}
\newcommand{\StudyPffftBatchY}{13.7}
\newcommand{\StudyPffftHybridCost}{49.8}
\newcommand{\StudyPffftHybridPeak}{8.15}
\newcommand{\StudyPffftScheduledX}{49.8}
\newcommand{\StudyPffftScheduledY}{8.15}

\newcommand{\StudyPlacementRatio}{7.82}

\newcommand{\StudyQuarterAge}{1.23}
\newcommand{\StudyQuarterBurst}{121}
\newcommand{\StudySimdAge}{4.98}
\newcommand{\StudySimdBurst}{93.6}
\newcommand{\StudySimdExtremeCost}{1080}
\newcommand{\StudySimdExtremePeak}{93.6}

\newcommand{\StudyVdspBatchX}{43.6}
\newcommand{\StudyVdspBatchY}{17.1}

\newcommand{\StudyVdspScheduledX}{59.4}
\newcommand{\StudyVdspScheduledY}{8.92}
\title{\textbf{CoopFFT: Bounded-Work Scheduling for \\FFT-Based Spectral Analysis in Real-Time Audio}}
\author{%
  \href{https://orcid.org/0000-0002-5703-4696}{Christian Kauten}\\
  \href{https://arhythmetic-units.com/research/coopfft/}{Arhythmetic Units}\\
  \small\href{mailto:arhythmetic.units@gmail.com}{arhythmetic.units@gmail.com}}
\date{December 28, 2026}

\pgfplotsset{study/.style={
 width=\columnwidth,height=5.25cm,axis lines=left,axis line style={black!65},
 tick align=outside,tick style={black!60},ymajorgrids,grid style={black!12},
 label style={font=\small},tick label style={font=\footnotesize},
 legend style={font=\footnotesize,draw=none,fill=none},
 every axis plot/.append style={line width=0.95pt,mark size=2pt}}}
\begin{document}
\twocolumn[\maketitle
{\pdfbookmark[1]{Abstract}{abstract}}
\begin{abstract}
\noindent
Real-time spectral analysis requires balancing computational efficiency,
processing latency, and the distribution of computational work over time.
Conventional implementations of the fast Fourier transform (FFT) concentrate
computation at frame boundaries, potentially producing substantial
processing bursts despite low average computational cost. We present
CoopFFT, a cooperative scheduling approach to spectral analysis that
distributes computation across successive input samples. The method combines
a resumable radix-2 FFT with incremental windowing, spectrum reconstruction,
and smoothing. We derive an integer scheduling rule that bounds the
deviation from proportional work allocation to less than one computational
credit over any contiguous block of samples. We evaluate the approach
against conventional and hybrid FFT implementations in two real-time audio
spectrum visualizers. Our results demonstrate that cooperative scheduling
can substantially reduce processing bursts at the expense of additional
computational overhead and publication latency. We examine this trade-off
and identify the conditions under which cooperative scheduling offers a
practical advantage over conventional batch processing.
\end{abstract}
\par\vspace{0.7em}
\par\vspace{1.4em}
]
\section{Introduction}
A spectrum analyzer need not generate audio to interfere with audio
processing. If its FFT runs on the audio engine thread, the engine must finish
that work before it can deliver the next block of sound. Computing a spectrum
only a few dozen times per second can make the average cost look modest while
leaving occasional blocks much more expensive than their neighbors. Several
analyzers updating together can compound the burst.

This problem motivated CoopFFT (Cooperative Fast Fourier Transform), the
analysis approach implemented in Fourier, a spectrum analyzer for the VCV
Rack modular synthesizer. Rack invokes a module's processing function once
per sample~\cite{rack}. The FFT was therefore built to advance a little on
each invocation: execute some butterflies, save the current position, and
resume when the next sample arrives. Analysis remains in the ordinary
processing loop. The display receives the completed spectrum later, while
audio processing continues between pieces of the transform. CoopFFT names
the resumable FFT and its surrounding analysis pipeline.

A radix-2 FFT still takes $O(N\log N)$ operations for $N$ samples.
A visualizer can defer the result because its output is a display update.
The design question is how much burst reduction a given delay buys.

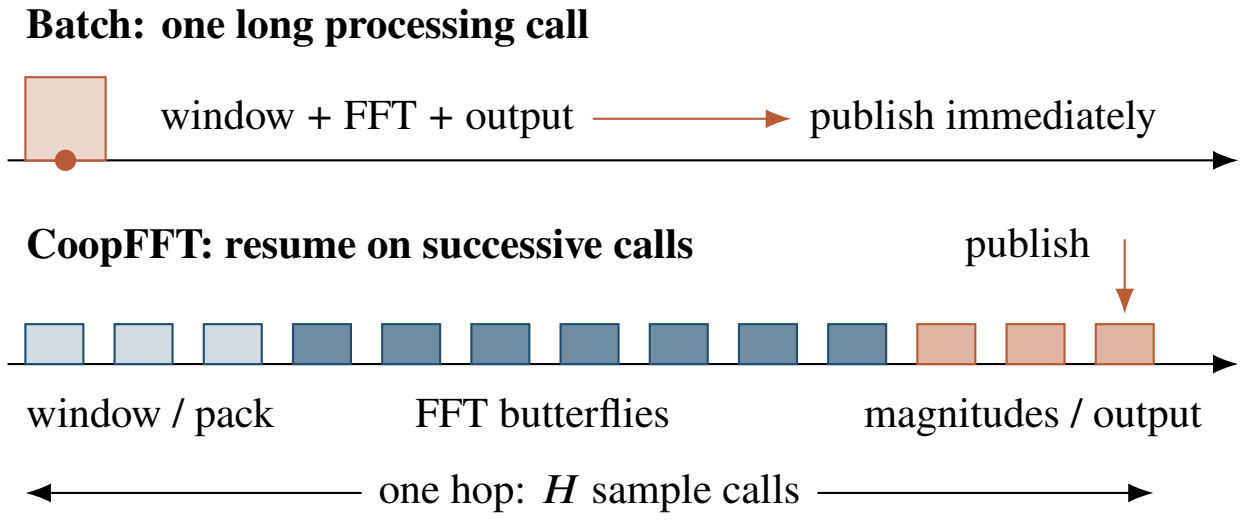
\begin{figure}[tb]
\centering
\begin{tikzpicture}[x=0.59cm,y=0.55cm,font=\footnotesize,>=Latex]
\node[anchor=west] at (0,3.85) {\textbf{Batch: one long processing call}};
\draw[->] (0,2.25) -- (13.8,2.25);
\draw[fill=accent!25,draw=accent] (0.2,2.25) rectangle (1.1,3.25);
\fill[accent] (0.65,2.25) circle (2pt);
\node[anchor=west] (batch) at (1.5,2.75) {window $+$ FFT $+$ output};
\node[anchor=east] (immediate) at (13.1,2.75) {publish immediately};
\draw[->,accent] (batch.east) -- (immediate.west);
\node[anchor=west] at (0,1.2) {\textbf{CoopFFT: resume on successive calls}};
\draw[->] (0,-0.2) -- (13.8,-0.2);
\foreach \x in {0.2,1.2,2.2} {
  \draw[fill=ink!20,draw=ink] (\x,-0.2) rectangle +(0.65,0.48);
}
\foreach \x in {3.2,4.2,5.2,6.2,7.2,8.2,9.2} {
  \draw[fill=ink!65,draw=ink] (\x,-0.2) rectangle +(0.65,0.48);
}
\foreach \x in {10.2,11.2,12.2} {
  \draw[fill=accent!45,draw=accent] (\x,-0.2) rectangle +(0.65,0.48);
}
\node[anchor=north west] at (0,-0.38) {window / pack};
\node[anchor=north] at (6,-0.38) {FFT butterflies};
\node[anchor=north east] at (13.6,-0.38) {magnitudes / output};
\node[inner sep=3pt] (hop) at (6.525,-1.75) {one hop: $H$ sample calls};
\draw[<-] (0.2,-1.75) -- (hop.west);
\draw[->] (hop.east) -- (12.85,-1.75);
\draw[->,accent] (12.525,1.3) -- (12.525,0.4);
\node[anchor=east] at (12.35,1.2) {publish};
\end{tikzpicture}
\caption{The same selected frame can be computed at its endpoint or spread
over the following hop. Input capture continues in both cases. Bars are
conceptual work slices, not timing measurements; stages and bar heights are
not to scale. CoopFFT publishes the result on the last call.}
\label{fig:schedule}
\vspace{-10pt}
\end{figure}

Scheduling butterflies alone is insufficient. Windowing and arranging the
input, reconstructing a real spectrum, computing magnitudes, and preparing
output can each leave a large loop at a frame boundary. The implementation
studied here distributes those operations too. It selects a frame, preserves
its input while new samples arrive, advances the analysis in dependency order,
and publishes the completed result at the end of a fixed number of calls.
Figure~\ref{fig:schedule} illustrates this change in execution.

We make three contributions. First, we give a resumable implementation of
the complete analysis pipeline, including input retention and publication.
Second, we derive a bound for every contiguous block of calls, even when
the block straddles frame boundaries. Third, we separate the effect of
scheduling a fixed implementation from the cost of choosing a different FFT
kernel. This distinction matters in practice. Optimized native transforms
can be efficient enough that distributing only the surrounding work gives
both lower peaks and lower total cost than resuming individual butterflies.

\section{Background and Related Work}
The FFT reduces the arithmetic required to evaluate the discrete Fourier
transform~\cite{cooley1965}; real-input algorithms exploit conjugate symmetry
to avoid redundant work~\cite{sorensen1987}. Repeating a windowed transform
at a fixed hop produces a short-time spectral representation~\cite{allen1977}.
Window choice controls the familiar tradeoff between frequency resolution and
spectral leakage~\cite{harris1978}. The present work preserves these analysis
choices and changes the execution schedule.

Time distribution has direct precedents. Lo and Lee describe FFT methods for
online spectral analysis~\cite{lo1999}. They form local butterflies as
input becomes available during acquisition. CoopFFT begins with a complete
selected frame and uses the following update interval as its work budget. Hurchalla applies a time-distributed
FFT to low-latency convolution~\cite{hurchalla2010}. Battenberg and
Avi\v{z}ienis compare cooperative and preemptive implementations of partitioned
convolution on conventional operating systems~\cite{battenberg2011}. Their
cooperative design distributes work within the host's processing thread and
uses FFTW for small transform leaves. These studies establish both the idea
of spreading FFT work and the importance of choosing an execution granularity.
For a convolution engine the output must meet an audio deadline. For a
display we can instead choose when a complete spectrum becomes visible.
We use that freedom to budget every stage down to the final output bin and
to compare a resumable transform with indivisible native transforms.

Other methods change the computation across successive frames. The sliding
DFT updates a spectrum as samples enter and leave a moving window~\cite{jacobsen2003}.
Such reuse is attractive for frequent updates, but it brings different
numerical and windowing considerations. Here each selected frame is
transformed afresh. The method supports the analyzer's existing windows and
arbitrary integer hops without maintaining a recursive spectral estimate.
Sliding transforms are an alternative design, not a measured baseline in this
study.

Finally, execution efficiency is distinct from scheduling flexibility. FFTW
selects transform decompositions for the target machine~\cite{frigo2005};
PFFFT and Apple's vDSP provide native optimized
implementations~\cite{pffft,vdsp}. We compare with all three and include
hybrids that distribute the surrounding analysis while keeping a native FFT
call intact. This exposes the practical question: how much of the benefit
requires interrupting the transform itself, and how much can be obtained by
scheduling the work around it?
\section{CoopFFT: Scheduling the Analysis}
\label{sec:method}
\subsection{Frames and processing calls}
Let $x[n]$ be a real signal sampled at $f_s$\,Hz. The analyzer uses a
power-of-two transform length $N$ and an integer hop $H\ge1$, the number of
samples between successive frame endpoints. Frame $r$ ends at $t_r=rH$ and
contains
\begin{equation}
 u_r[m]=x[t_r-N+1+m]w[m],\quad 0\le m<N,
 \label{eq:frame}
\end{equation}
where $w[m]$ is the selected window, including any fixed gain normalization.
Its spectrum is
\begin{equation}
 X_r[k]=\sum_{m=0}^{N-1}u_r[m]e^{-j2\pi km/N}.
 \label{eq:dft}
\end{equation}
Deferring computation changes when this result is available, not the samples
in the sum. In particular, later input must not overwrite a sample before the
scheduled windowing operation has read it.

A \emph{sample call} advances the engine by one sample. A \emph{block}
contains $D$ such calls and is the unit delivered by the audio host. The hop
and block size need not match or divide one another. At 48\,kHz, a block of
64 samples has a time budget of 1.333\,ms; a hop of 1024 samples gives
21.33\,ms between spectra. These are different clocks: distributing a frame
over its hop can move work out of one block and into subsequent blocks.

\subsection{A resumable FFT}
An iterative radix-2 FFT traverses stages, groups within a stage, and pairs
within a group. A butterfly reads two coefficients, multiplies one by a
precomputed twiddle factor, and replaces the pair by their sum and difference.
Saving the current stage, group, and pair is enough to resume the traversal.
The coefficient array remains in place between calls. Pausing introduces no
new transform mathematics: when resumed, the next butterfly sees the same
operands that an uninterrupted traversal would have produced.

For real input, pair the windowed samples as
$z[m]=u_r[2m]+j u_r[2m+1]$ and compute an $M=N/2$ point complex FFT.
Standard real-spectrum reconstruction then produces the $K=M+1$ bins from
DC through Nyquist~\cite{sorensen1987}. The complex traversal contains
\begin{equation}
 B=\frac{M}{2}\log_2 M=\frac{N}{4}\log_2(N/2)
 \label{eq:butterflies}
\end{equation}
butterflies. The traversal indices require constant storage; the coefficient
and lookup arrays require $O(N)$ storage. Any partition of this ordered
traversal preserves the result within the same arithmetic implementation.
This does not imply bitwise agreement with a different FFT library.

\subsection{Include the work around the FFT}
The analyzer divides each frame into four stages
(Table~\ref{tab:stages}). First, it windows pairs of retained input samples
and stores them in the FFT's permuted order. Next, it executes the
butterflies. It then reconstructs positive-frequency bins and computes their
magnitudes. Finally, it applies enabled smoothing and emits display data one
bin at a time. Each stage finishes before the next begins; a sample call can
cross a stage boundary if it has work left to do.

\begin{table}[tb]
\centering\small
\setlength{\tabcolsep}{4pt}
\begin{tabularx}{\linewidth}{@{}l>{\raggedright\arraybackslash}Xr@{}}
\toprule
Stage & One operation & Credits \\
\midrule
Prepare & Window, pack, and permute an input pair & $pM$ \\
Transform & Execute one complex butterfly & $B$ \\
Magnitude & Reconstruct one bin; compute magnitude and optional prefix sum & $K$ \\
Output & Smooth one bin and write its display data & $oK$ \\
\bottomrule
\end{tabularx}
\caption{CoopFFT stages for real input. $M=N/2$ pairs and $K=M+1$ bins
are processed in order. The last column gives the total credits per stage;
$p$ and $o$ are preparation and output weights.}
\label{tab:stages}
\end{table}

Frequency smoothing uses prefix sums of the magnitudes. Once those sums are
complete, the mean over any contiguous bin range needs two prefix reads and
a subtraction rather than a loop over that range. Temporal smoothing updates
one stored value per bin. Thus neither form of smoothing adds an unscheduled
whole-spectrum pass on the publication call. The display callback must also
perform bounded work per bin; an arbitrary expensive callback would defeat
the schedule.

To account for operations with different costs, the implementation assigns
integer \emph{credits}. Most operations use one credit. Rebuilding window
coefficients uses $p=4$ credits per input pair, compared with $p=1$ when the
cache is ready. Output uses $o=2$ credits per bin for Fourier's four-channel
display conversion and $o=1$ otherwise. A weighted operation executes at its
first credit; the remaining credits defer later work. These are engineering
weights, not measurements of equal execution time. The total is
\begin{equation}
 W=pM+B+(1+o)K.
 \label{eq:work}
\end{equation}
The weights affect where work falls within the hop without changing the
computed spectrum or the chosen publication time.

\subsection{An exact completion schedule}
Number a frame's sample calls $s=1,\ldots,H$, starting with the call that
captures its endpoint. Assign call $s$ the quota
\begin{equation}
 q_s=\floor{\frac{sW}{H}}-\floor{\frac{(s-1)W}{H}}.
 \label{eq:quota}
\end{equation}
The cumulative count after $s$ calls is $\floor{sW/H}$, so all $W$ credits
have been consumed after exactly $H$ calls. Every call receives either
$\floor{W/H}$ or $\ceil{W/H}$ credits. An integer quotient and remainder
implement the rule without dividing on every sample:
\begin{lstlisting}
// Once per frame configuration:
base = W / H; remainder = W % H;
// At frame start: error = 0.
// On each sample call:
quota = base;
error += remainder;
if (error >= H) { error -= H; ++quota; }
advance_analysis(quota);
if (++phase == H) { publish(); phase = 0; }
\end{lstlisting}
Here \code{advance\_analysis} consumes credits in the stage order above,
preserving the current stage and its cursor. Input capture occurs on every
call, including calls whose quota is zero. Publication waits for the fixed
boundary even if the last weighted operation has already executed.

\paragraph{Proposition (arbitrary block alignment).}
Fix positive integers $W,H$ and repeat the schedule without interruption.
For any $D\geq 1$ calls after $a\geq 0$ elapsed calls, the credit count
$Q(a,D)$ satisfies
\begin{equation}
 \floor{DW/H}\leq Q(a,D)\leq\ceil{DW/H}.
 \label{eq:block}
\end{equation}
\emph{Proof.} The cumulative count $F(s)=\floor{sW/H}$ obeys
$F(s+H)=F(s)+W$, so its differences repeat across frame boundaries.
Summing Equation~\eqref{eq:quota} telescopes to
\[
 Q(a,D)=F(a+D)-F(a)=\floor{DW/H+\theta},
\]
where $\theta=aW/H-F(a)\in[0,1)$. The two bounds follow immediately.
\hfill$\square$

Thus a block differs from its proportional allocation by less than one
credit. A weighted operation starts on its first credit, so the number of
operations started is at most $Q(a,D)$. Charging each start its full weight
can add up to $\max(p,o,1)-1$ credits at the right boundary. A change in
weights or hop requires applying the bound separately on each fixed segment.

For a cached scalar frame with $N=4096$ and $H=1024$, $W=17410$:
1022 calls consume 17 credits and two consume 18. Any 64 consecutive calls
consume either 1088 or 1089 credits, including across a frame boundary.
More generally, when $H$ is proportional to $N$, the maximum per-sample
quota grows as $O(\log N)$ while a batch frame still requires
$O(N\log N)$ work at once. The schedule bounds operation counts, not
elapsed time: instruction costs, memory effects, and operating-system
interruptions are outside that arithmetic statement.

Keeping the frame clock separate from arithmetic completion is essential.
A fixed rounded quota such as $\ceil{B/H}$ butterflies per call can finish
early. Restarting immediately would change the actual update rate and any
smoothing calibrated to it. Equation~\eqref{eq:quota} distributes the
remainder across the intended interval and retains the requested cadence.

\subsection{Input lifetime and result delay}
The frame selected at $t_r$ is published at $t_r+H-1$. Measured from its
newest sample, the delay is therefore
\begin{equation}
 A_{\mathrm{endpoint}}=(H-1)/f_s.
 \label{eq:age}
\end{equation}
Measured from the window center, add $(N-1)/(2f_s)$. For the 4096-point,
1024-hop example at 48\,kHz, these ages are 21.31 and 63.97\,ms,
respectively. Even an immediate batch transform has the window-center age;
distribution adds the time spent advancing the frame. These are logical
sample-clock ages, excluding computation time, audio buffering, and repaint.

A preallocated input ring with capacity $N_{\max}+H_{\max}$ retains every
selected sample until analysis finishes. At most $H-1$ later samples arrive
before publication, so the oldest sample of the $N$-sample frame cannot be
overwritten. Windowing can therefore proceed incrementally without a bulk
frame copy. The first frames use zero padding for input that predates startup.
With fixed settings, only one frame is in progress and successive results are
published exactly $H$ samples apart.
\section{Implementation in VCV Rack}
\label{sec:implementation}
CoopFFT is implemented by the header-only C++ class
\code{SpectrumAnalysis<T>} and used by two modules in the Arhythmetic Units
plugin. Fourier displays four spectra, using the four lanes of Rack's SIMD
sample type as independent channels. Spectre displays a scalar spectrogram.
Neither module has an audio output, but both analyze input on the engine
thread. The scheduling code depends on arithmetic operations on \code{T},
not on Rack or its graphics API.

Storage and maximum-size twiddle and permutation tables are prepared before
sample processing. Smaller transforms reuse those tables by changing indices
and strides. Window coefficients are cached and rebuilt incrementally after
a relevant setting change. The scalar path retains the ordinary butterfly
traversal; dense SIMD work is dispatched in contiguous segments within the
same sample quota to reduce repeated setup. This preserves the scheduling
bound without requiring a function dispatch for every individual butterfly.

At each frame boundary the modules latch analysis settings. Length changes
invalidate input and averaging history logically; reset or sample-rate changes
cancel partial analysis. Smoothing and display-coordinate caches rebuild in
scheduled per-bin operations. Steady-state analysis and live window, length,
and smoothing changes use prepared storage. Increasing the sample rate can
require growing Fourier's input ring in the host's sample-rate callback;
that lifecycle operation is outside the per-sample guarantee.

Publishing a spectrum must not reintroduce a large copy or expose unfinished
data to the display. Each bin is written into producer-owned storage. At
completion, a single-producer/single-consumer mailbox exchanges ownership using
acquire/release atomics. The UI keeps its current slot while the engine fills
another. Fourier publishes a completed curve; Spectre publishes completed
history columns and constructs its image on the UI thread. A slow consumer
can miss intermediate updates, but it does not observe a partially written
spectrum. This ownership rule is separate from the arithmetic schedule.

The deployed defaults also make the latency choice concrete. Fourier uses
$N=2048$ and a 30\,ms hop ($H=1440$ at 48\,kHz); Spectre uses $N=2048$
and $H=1024$. Both default to a flattop window. The schedule adds nearly one
hop before publication, not one hop of audio output latency: these modules
produce display data only. Display polling and rendering add further delay.
The study below measures processing and logical publication age; it does not
evaluate the perceptual acceptability of that display response.
\section{Experimental Method}
\label{sec:evaluation}
The evaluation asks two questions: does spreading a fixed implementation
reduce processing bursts, and how does that tradeoff compare with native
FFT-based analysis inside a real host engine? We use the retained study
collected on September 30, 2026: two separately prepared sessions on one Apple
M1 Pro laptop running macOS 26.6.2, with Apple Clang 21.0.0. The measured C++ uses the Rack build flags,
including \code{-O3} and
\code{-funsafe-math-optimizations}; dependency identities and complete compile
commands are archived. Both sessions use the same executable and sources. Each planned
configuration was
run in two fresh processes per session, giving four processes per comparison
row. The complete campaign contains 194 planned cells and 776 processes,
including scaling, numerical stress, and lifecycle cases beyond the selections
reported here. We selected the middle baseline length to isolate placement,
the largest transform at the short hop to expose the cost of an indivisible
kernel, and aligned default modules to study coincident bursts. These are
descriptive selections from two pilot sessions. The full grid is available
for checking how far the comparisons generalize.

\subsection{Comparisons and workloads}
The \emph{CoopFFT batch} and \emph{CoopFFT scheduled} controls use the same
scalar implementation, storage, arithmetic, and frame endpoints. Batch spends
all credits in the endpoint call; scheduled execution spends them according to
Equation~\eqref{eq:quota}. This isolates placement within the implementation.
Unless marked batch, CoopFFT denotes the scheduled mode.

The native controls use PFFFT, FFTW, or vDSP for the transform. Each provider
has a batch path and a \emph{hybrid}: the hybrid distributes input preparation
and output processing but executes the native FFT and any required reordering
as one indivisible call. Within each provider, the two paths share retained
input, windowing, magnitude calculation, and smoothing. Native layouts are
used directly where possible. vDSP uses vectorized preparation and batched
four-channel transforms; FFTW uses reusable real plans, including batched
plans for four channels, with single-threaded \code{FFTW\_MEASURE} planning
and no imported wisdom. Plan creation occurs before measurement.

Controlled comparisons use 48\,kHz input, 64-sample blocks, a Hann window,
and no smoothing unless stated otherwise. The main scalar comparison uses
$N=4096$, $H=1024$. A four-channel comparison uses $N=16384$, $H=240$
and varies the hybrid's completion interval while keeping the hop fixed.
The scalar input mixes two tones with seeded noise. The four-channel and
Fourier host comparisons use distinct inputs on the four active ports or
lanes. Controlled calls feed a common output sink. They measure complete analysis,
but omit module input conditioning and display conversion.

Host comparisons run complete Fourier modules through Rack's
\code{stepBlock()} entry point, including worker synchronization. Native
controls replace the analysis inside the same module shell, retaining input
conditioning, display conversion, and publication. The reported host rows use
Fourier's defaults, one or four engine threads, and four or sixteen modules.
Aligned modules share frame endpoints; staggered modules start at different
phases. No background modules or display consumer are active in these rows.
The host is paced at the nominal block period; controlled analysis runs
continuously. Results from those different execution regimes are not treated
as interchangeable timings.

\subsection{Measurements and replication}
We measure the duration of each whole processing block. To keep sparse FFT
bursts visible, the primary statistic takes the longest block intersecting
each complete frame-to-frame hop, then reports the median of those maxima.
We call this the \emph{typical hop peak}. A block crossing a hop boundary
counts in both intervals. The same full-hop interval is used for immediate
and delayed publication. Thus a batch method is not favored merely because
it publishes sooner, and a rare frame boundary does not disappear beneath a
callback percentile. In host runs we pool hop maxima across analyzers
within a process. Aligned analyzers repeat the same engine observations.
Staggered analyzers can share blocks. Neither increases the replication count.

Aggregate cost is the sum of instrumented block wall times divided by engine
samples, in ns/sample. It includes dispatch, timing overhead, and
interruptions; it is not an independently measured throughput or CPU
utilization figure. A \emph{compute-budget exceedance} occurs when a timed
block takes longer than $D/f_s$. A \emph{release miss} occurs when the paced
host finishes after its scheduled deadline, including wake lateness and any
backlog. Neither statistic is an audio-device underrun count.

Every process warms up for 16 nominal hops. Setup, correctness replay, and
result serialization are outside the timed blocks. Within each session we
average the two process costs and take the median of their hop-peak
summaries; the published result weights the two sessions equally. Bracketed
ranges show the two session summaries. We also report the 95th and 99th
percentiles of hop maxima, taking rank $\ceil{pn}$ in each sorted sample
of size $n$ for quantile $p$ and applying the same averaging across processes
and sessions. The maximum block is the largest observation across all four
processes. Each host process in Table~\ref{tab:conference-host} spans only
4096 blocks (5.46\,s), or 182 complete hops per aligned analyzer. Its 99th
percentile therefore depends on very few distinct bursts. We retain
all processes and slow observations. With two sessions on one machine,
treating individual blocks as independent replicates would overstate the
evidence~\cite{kalibera2013}.

The operator prepared the machine offline, on AC power with Low Power Mode
disabled, and closed unnecessary applications. Pre/post snapshots still show
macOS service activity. No affinity, frequency lock, or real-time thread
priority was applied. Timings therefore describe this host and build under
the recorded conditions rather than worst-case execution time.

\subsection{Numerical verification}
Every measured path has a separate output replay checked against a direct
DFT at small lengths and a separately structured double-precision FFT at
larger lengths. Complete-module references also model input conditioning and
display conversion. Relative vector $\ell_2$ and $\ell_\infty$ errors must
stay within $3\times10^{-4}$ for float or $10^{-10}$ for double; a zero
reference requires zero output. Long module decays have a separately flagged
region affected by flush-to-zero and display mapping, checked against an
explicit absolute floor and excluded from relative-accuracy claims.

The validation script derives the tables and plot coordinates from the
compact measurements. The typeset source embeds the resulting values. The archive contains per-process summaries. Raw block traces are outside
the public deposit.
\section{Results}
\label{sec:results}
\subsection{Distribution reduces bursts, with overhead}
Table~\ref{tab:conference-baselines} isolates work placement and compares
native alternatives. Scheduling scalar CoopFFT reduces
the typical hop peak from \StudyBatchPeak{} to
\StudyCorePeak\,$\mu$s, a factor of \StudyPlacementRatio. Aggregate
instrumented cost rises from \StudyBatchCost{} to
\StudyCoreCost\,ns/sample, an increase of about 18\%. The same FFT
arithmetic is being performed in smaller pieces; the result is less
concentrated execution rather than less total work.

\begin{table}[htbp]
\centering\small
\begin{tabular}{@{}lrr@{}}
\toprule
Analysis path & Cost & Peak [sessions] \\
\midrule
CoopFFT batch & 68.3 & 52.2 [51.2--53.1] \\
CoopFFT scheduled & 80.3 & \textbf{6.67} [6.25--7.08] \\
PFFFT batch & \textbf{41.3} & 13.7 [13.1--14.3] \\
PFFFT hybrid & 49.8 & 8.15 [7.4--8.9] \\
vDSP batch & 43.6 & 17.1 [16.8--17.4] \\
vDSP hybrid & 59.4 & 8.92 [8.85--8.98] \\
FFTW batch & \textbf{41.3} & 21.8 [20.7--22.9] \\
FFTW hybrid & 46.6 & 12.5 [11.6--13.4] \\
\bottomrule
\end{tabular}
\caption{Scalar analysis, $N=4096$, $H=1024$, $D=64$, Hann, no smoothing. Cost is instrumented ns/sample; peak is the typical hop peak in $\mu$s. Brackets give the two session summaries. Each row contains four processes, 16,384 blocks, and 1,024 complete hops. No block exceeded the 1,333\,$\mu$s budget. Lower is better; bold marks minima at displayed precision.}
\label{tab:conference-baselines}
\end{table}

\begin{figure}[tb]
\centering
\begin{tikzpicture}[font=\footnotesize]
\begin{axis}[study,xlabel={Instrumented cost (ns/sample)},
 ylabel={Typical hop peak ($\mu$s)},xmin=36,xmax=85,xtick={40,50,60,70,80},
 ymode=log,ymin=5,ymax=65,ytick={6,10,20,40,60},yticklabels={6,10,20,40,60}]
\addplot[ink,mark=*,mark options={fill=white},mark indices={1}] coordinates
 {(\StudyCoopBatchX,\StudyCoopBatchY) (\StudyCoopScheduledX,\StudyCoopScheduledY)}
 node[pos=0,left]{CoopFFT};
\addplot[ink,only marks,mark=*] coordinates {(\StudyCoopScheduledX,\StudyCoopScheduledY)};
\addplot[accent,mark=square*,mark options={fill=white},mark indices={1}] coordinates
 {(\StudyFftwBatchX,\StudyFftwBatchY) (\StudyFftwScheduledX,\StudyFftwScheduledY)}
 node[pos=0,above right]{FFTW};
\addplot[accent,only marks,mark=square*] coordinates {(\StudyFftwScheduledX,\StudyFftwScheduledY)};
\addplot[black!75,mark=triangle*,mark options={fill=white},mark indices={1}] coordinates
 {(\StudyPffftBatchX,\StudyPffftBatchY) (\StudyPffftScheduledX,\StudyPffftScheduledY)}
 node[pos=1,below]{PFFFT};
\addplot[black!75,only marks,mark=triangle*] coordinates {(\StudyPffftScheduledX,\StudyPffftScheduledY)};
\addplot[teal!80!black,mark=diamond*,mark options={fill=white},mark indices={1}] coordinates
 {(\StudyVdspBatchX,\StudyVdspBatchY) (\StudyVdspScheduledX,\StudyVdspScheduledY)}
 node[pos=1,right]{vDSP};
\addplot[teal!80!black,only marks,mark=diamond*] coordinates {(\StudyVdspScheduledX,\StudyVdspScheduledY)};
\end{axis}
\end{tikzpicture}
\caption{Scalar tradeoffs at 4096 points (Table~\ref{tab:conference-baselines}).
Each line joins batch (open) to scheduled or hybrid (filled) for one kernel.
Lower is less bursty and farther left is cheaper. The peak axis is logarithmic.}
\label{fig:cost}
\end{figure}
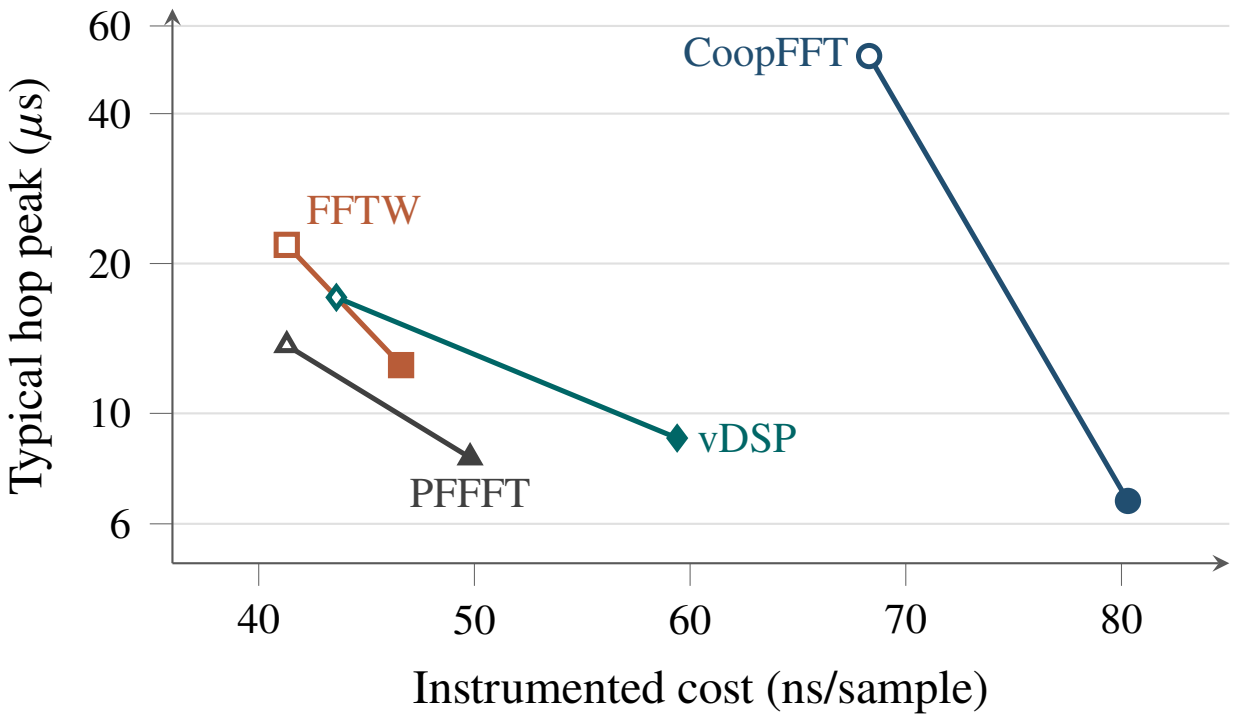

Figure~\ref{fig:cost} shows how the cost of reducing bursts varies by kernel.
All three native hybrids also lower the peak relative to their own batch
paths. PFFFT, for example, moves from \StudyPffftBatchPeak{} to
\StudyPffftHybridPeak\,$\mu$s while cost rises from
\StudyPffftBatchCost{} to \StudyPffftHybridCost\,ns/sample. Native hybrids
can therefore recover much of the burst reduction with lower aggregate cost
than CoopFFT. CoopFFT has the
lowest typical peak at this scalar configuration, but it has the highest
cost. There is no single winner on both measures.

Across the campaign's three baseline lengths, four implementation families,
and two sessions, the distributed or hybrid member has the lower session
hop-peak summary in all 24 comparisons. These are related observations on one
machine, not 24 independent replications. Moreover, every typical peak in
Table~\ref{tab:conference-baselines} is small relative to the
1,333\,$\mu$s block budget. This experiment establishes the scheduling
effect; complete-host measurements determine whether the saved headroom is
substantial in a patch.

\subsection{A shorter schedule delivers earlier, larger bursts}
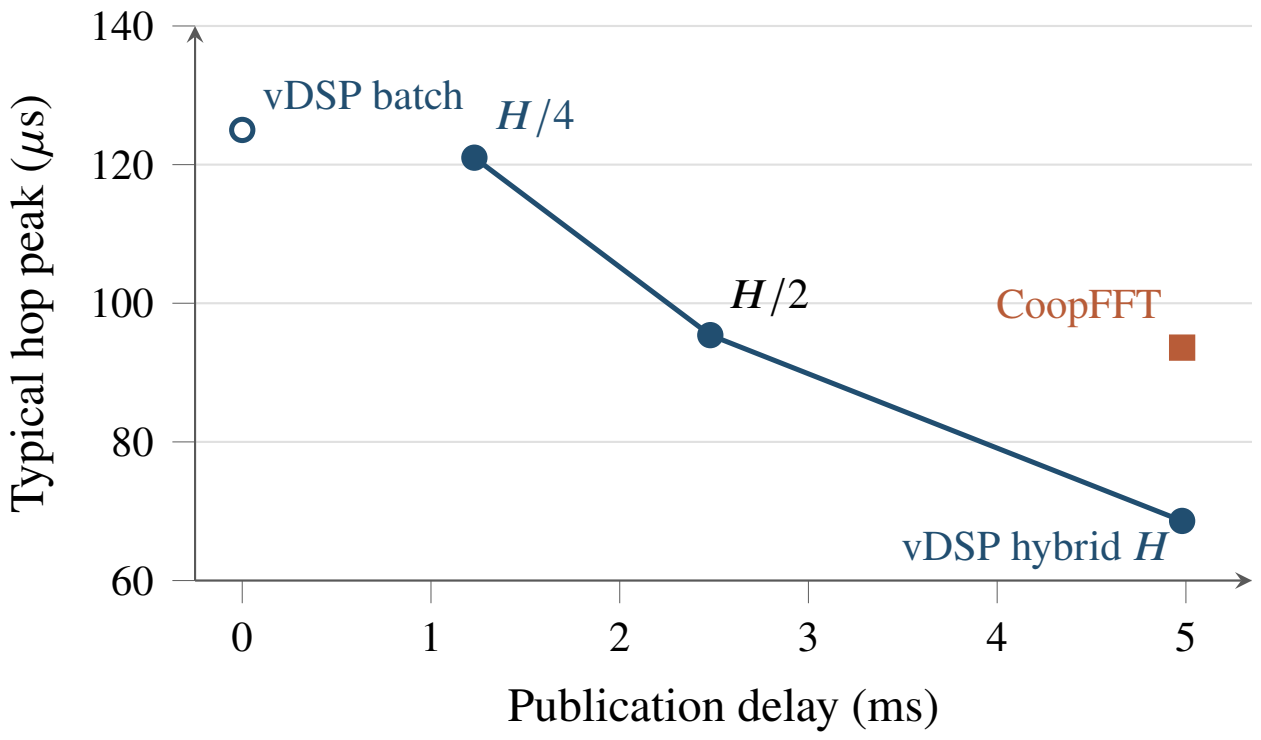
\begin{figure}[tb]
\centering
\begin{tikzpicture}[font=\footnotesize]
\begin{axis}[study,xlabel={Publication delay (ms)},ylabel={Typical hop peak ($\mu$s)},
 xmin=-0.25,xmax=5.35,ymin=60,ymax=140,xtick={0,1,2,3,4,5},ytick={60,80,100,120,140}]
\addplot[ink,only marks,mark=o] coordinates {(\StudyImmediateAge,\StudyImmediateBurst)}
 node[above right]{vDSP batch};
\addplot[ink,mark=*] coordinates {(\StudyQuarterAge,\StudyQuarterBurst)
 (\StudyHalfAge,\StudyHalfBurst) (\StudyFullAge,\StudyFullBurst)}
 node[pos=0,above right]{$H/4$} node[pos=1,below left,inner sep=1.5pt]{vDSP hybrid $H$};
\node[above right] at (axis cs:\StudyHalfAge,\StudyHalfBurst) {$H/2$};
\addplot[accent,only marks,mark=square*] coordinates {(\StudySimdAge,\StudySimdBurst)}
 node[above left]{CoopFFT};
\end{axis}
\end{tikzpicture}
\caption{Four-channel analysis at 16384 points (Table~\ref{tab:conference-horizons}).
The line connects the three measured hybrid settings. At the same full-hop
delay, the vDSP hybrid has a smaller burst than CoopFFT.}
\label{fig:horizon}
\end{figure}

A native hybrid can finish within $H$, $H/2$, or $H/4$ sample calls, then
only capture input until the next frame endpoint. Table~\ref{tab:conference-horizons}
shows this tradeoff for four-channel vDSP analysis at a larger transform and
shorter hop. Reducing the completion interval from 240 to 60 calls cuts
endpoint-to-publication age from 4.98 to 1.23\,ms. The typical peak rises
from \StudyHorizonFullPeak{} to
\StudyHorizonQuarterPeak\,$\mu$s, approaching the batch peak of
125\,$\mu$s. Figure~\ref{fig:horizon} compares the paths at equal publication ages.
The unchanged native transform remains indivisible; the
surrounding work becomes more densely packed.

\begin{table}[htbp]
\centering\small
\begin{tabular}{@{}lrrr@{}}
\toprule
Path & Age (ms) & Cost & Peak \\
\midrule
vDSP batch & \textbf{0} & \textbf{544} & 125 \\
vDSP $H/4$ & 1.23 & 568 & 121 \\
vDSP $H/2$ & 2.48 & 594 & 95.4 \\
vDSP $H$ & 4.98 & 589 & \textbf{68.6} \\
CoopFFT $H$ & 4.98 & 1080 & 93.6 \\
\bottomrule
\end{tabular}
\caption{Four channels, $N=16384$, $H=240$, $D=64$, Hann. Age runs from endpoint to publication. Cost covers all four channels in ns/sample. Peak is the typical hop peak in $\mu$s. Each row includes four processes and 3,840 blocks. Fractions of $H$ give the number of calls available to finish each frame. Lower is better; bold marks minima at displayed precision.}
\label{tab:conference-horizons}
\end{table}

This configuration also shows a limit of CoopFFT. Its four-channel SIMD
path costs \StudySimdExtremeCost\,ns/sample with a
\StudySimdExtremePeak\,$\mu$s typical peak. The full-hop vDSP hybrid
costs \StudyHorizonFullCost\,ns/sample with a
\StudyHorizonFullPeak\,$\mu$s peak. Here the native hybrid is better on
both recorded measures. The benefit of interrupting every butterfly therefore
depends on transform size, hop, channel organization, and native kernel cost.

\subsection{Coincident bursts in the Rack engine}
With four aligned Fourier modules on one Rack engine thread, CoopFFT
has a \StudyHostCorePeak\,$\mu$s typical hop peak,
compared with \StudyHostBatchPeak\,$\mu$s for native vDSP batch and
\StudyHostHybridPeak\,$\mu$s for the vDSP hybrid
(Table~\ref{tab:conference-host}). These occupy approximately 15\%, 67\%,
and 32\% of the block budget. Unlike the scalar comparison, the difference
is a substantial fraction of the time available to the rest of the patch.
The cost is higher aggregate processing: CoopFFT uses
\StudyHostCoreCost\,ns/sample, versus \StudyHostBatchCost{} for batch and
\StudyHostHybridCost{} for hybrid. CoopFFT and the vDSP hybrid also defer
publication by nearly the 30\,ms hop.

\begin{table}[htbp]
\centering\footnotesize\setlength{\tabcolsep}{2.4pt}
\begin{tabular}{@{}lrrrrrr@{}}
\toprule
Analysis & Cost & Peak [sessions] & P99 & Max & Over & Late \\
\midrule
CoopFFT & 2300 & 201 [197--206] & 572 & 1016.2 & 0 & 18 \\
vDSP batch & 1730 & 890 [885--894] & 1098 & 1270.0 & 0 & 20 \\
vDSP hybrid & 2040 & 423 [417--428] & 835 & 3514.5 & 1 & 38 \\
FFTW batch & 1650 & 861 [767--954] & 1442 & 1927.4 & 3 & 419 \\
FFTW hybrid & 2010 & 420 [417--423] & 619 & 885.0 & 0 & 30 \\
\bottomrule
\end{tabular}
\caption{Rack engine, one thread, four aligned four-channel Fourier modules, $N=2048$, $H=1440$, $D=64$, flattop. Cost is engine wall time in ns/sample. Typical hop peak (with session summaries), hop P99 and maximum block time are in $\mu$s. Over counts blocks exceeding the compute budget. Late counts synthetic release misses including wake lateness. Each row covers four processes and 16,384 blocks.}
\label{tab:conference-host}
\end{table}

\begin{figure}[tb]
\centering
\begin{tikzpicture}
\begin{axis}[study,ybar,bar width=11pt,xtick={1,2,3},xticklabels={Median,P95,P99},
 ylabel={Hop maximum ($\mu$s)},ytick={0,400,800,1200},ymin=0,ymax=1400,
 xmin=0.45,xmax=3.55,legend columns=3,legend style={at={(0.5,1.03)},anchor=south,
 /tikz/every even column/.append style={column sep=3pt}},
 scaled y ticks=false,yticklabel style={/pgf/number format/1000 sep={}}]
\addplot[fill=ink,draw=ink] coordinates
 {(1,\StudyHostCoreMedian) (2,\StudyHostCoreUpper) (3,\StudyHostCoreTail)};
\addplot[fill=black!18,draw=black!70] coordinates
 {(1,\StudyHostHybridMedian) (2,\StudyHostHybridUpper) (3,\StudyHostHybridTail)};
\addplot[fill=accent,draw=accent] coordinates
 {(1,\StudyHostBatchMedian) (2,\StudyHostBatchUpper) (3,\StudyHostBatchTail)};
\legend{CoopFFT,vDSP hybrid,vDSP batch}
\draw[dashed] (axis cs:0.45,1333.33) -- (axis cs:3.55,1333.33);
\end{axis}
\end{tikzpicture}
\caption{Four aligned modules on one thread (Table~\ref{tab:conference-host}).
Bars summarize within-process quantiles of hop maxima. The dashed line
marks the 64-sample budget. Individual blocks can exceed it even when P99
falls below it.}
\label{fig:tail}
\end{figure}
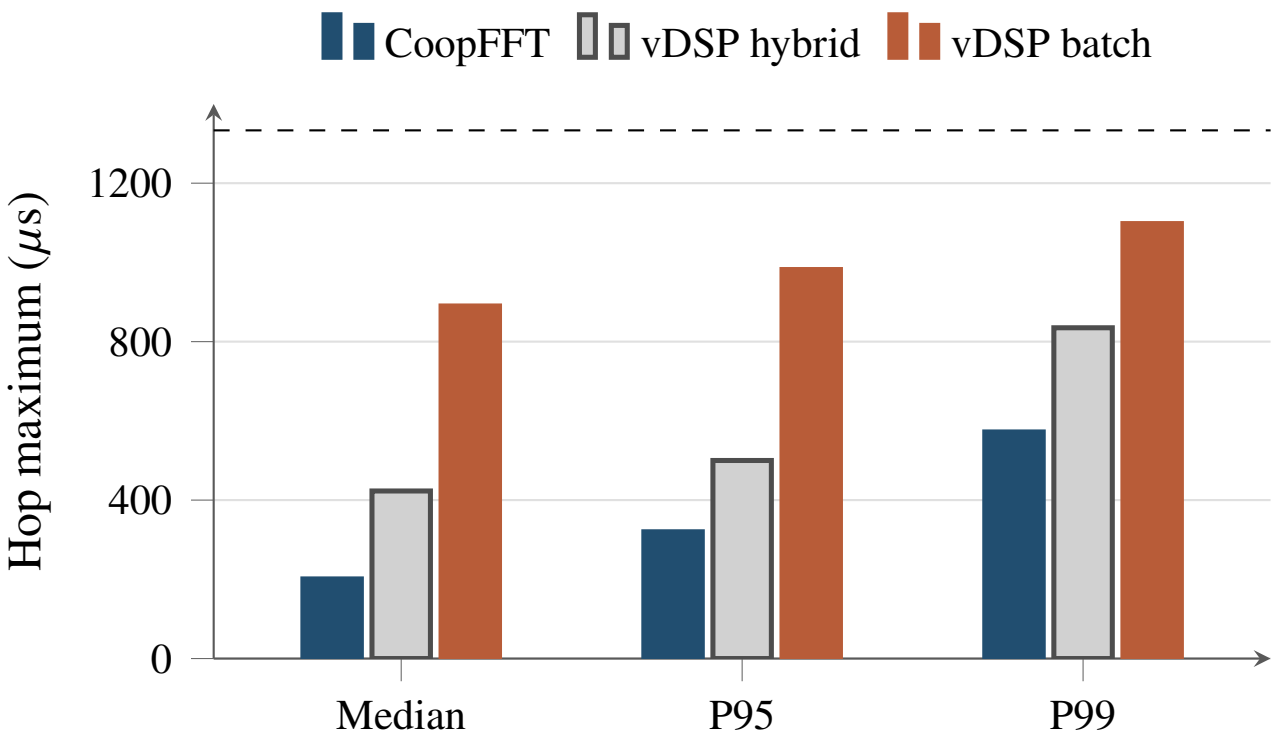

For CoopFFT and the two vDSP paths, Figure~\ref{fig:tail} shows that the
ordering persists at the 95th and
99th percentiles of hop maxima. The gap narrows in relative terms. The
CoopFFT median is about 23\% of the batch median, while its P99 is about
52\% of the batch P99. Neither path exceeded the compute budget here.
One hybrid block took 3.51\,ms, more than twice the budget, despite a
typical peak of only 0.42\,ms.

The FFTW controls give a similar median contrast (861 versus
420\,$\mu$s). Their release counts differ sharply. In the batch row,
419 releases finished late although only three blocks exceeded the compute
budget. The four processes contributed 77, 181, 158 and 3 late releases.
Such variation limits what the pooled counts can tell us about reliability.

With four engine threads and four aligned modules, the typical peaks converge
to about 100--115\,$\mu$s. Rack synchronizes its workers between
samples~\cite{rackengine}, but the experiment cannot isolate that cost from
core placement or power-state effects. The empty four-thread engine itself
consumes about three CPU-seconds per second of nominal audio, indicating that
its workers remain active between paced releases. The one-thread engine can
sleep. The contrast therefore changes more than available parallelism.

Alignment also matters. With sixteen modules on four threads, CoopFFT's
typical peak is \StudyHostManyCorePeak\,$\mu$s, compared with
\StudyHostManyBatchPeak\,$\mu$s for aligned vDSP batch. Staggering the
batch modules lowers their peak to
\StudyHostStaggerBatchPeak\,$\mu$s. Phase distribution can reduce the
coincidence of complete transforms without making them resumable, although an
individual module cannot generally choose the phases of unrelated modules.

Lower typical peaks do not establish better deadline reliability. In the
one-thread, four-module comparison, CoopFFT, vDSP batch, and hybrid miss
18, 20, and 38 synthetic releases respectively, across 16,384 blocks per row.
With sixteen aligned modules on four threads, CoopFFT misses 19 releases
and vDSP batch misses none. Empty-engine controls also have late releases.
Wake delays, interruptions, and backlog remain relevant even when the normal
processing burst is much smaller than the deadline.

\subsection{Operating and numerical limits remain visible}
Direct paced calls to a default Fourier module have a typical peak of
\StudyModuleDefaultPeak\,$\mu$s. At $N=16384$ with a 5\,ms hop, the
four-port module reaches \StudyModuleExtremePeak\,$\mu$s; enabling both
smoothing modes raises this to \StudyModuleBothPeak\,$\mu$s and produces
196 compute-budget exceedances in 3,840 blocks. Scheduling distributes the
work but cannot make arbitrarily demanding settings affordable. No paced
native complete-module control was collected at this extreme configuration.

All numerical replays pass their declared acceptance policies. The largest
ordinary float relative vector errors are below $4.1\times10^{-5}$, against
a $3\times10^{-4}$ budget. These results include high overlap,
non-power-of-two hops, silence, and serialized lifecycle changes. Relative
error can reach one in the separately flagged long-decay tail; that region
is covered only by its absolute floor. The tests substantiate the implemented
analysis within those policies, not uniform relative accuracy for every weak
spectral component.
\section{Discussion and Limitations}
The useful design choice is how much result delay to exchange for a smaller
processing burst. For a visualizer whose native batch analysis comfortably
fits the host budget, the added state and overhead of a resumable transform
may be unnecessary. When several transforms coincide or one transform
occupies a large share of the block, distribution can leave substantially more
headroom. The one-thread Rack result demonstrates that regime, while the
native hybrid results show that scheduling the surrounding stages may already
be sufficient.

The FFT kernel and the scheduling policy should therefore be chosen together.
An efficient native kernel reduces total work, but an indivisible call sets
a lower limit on how finely that work can be spread. A resumable kernel gives
more control over placement, but repeated indexing, dispatch, and smaller
memory operations can cost more. The measured four-channel example shows that
a sufficiently efficient native hybrid can beat CoopFFT
even on peak time. This is why operation-count bounds and timing measurements
answer different questions.

The delay also belongs in the design decision. A frame timestamp identifies
the analyzed signal, not when the user sees it. In the retained headless
consumer experiment at 60\,Hz, default Fourier snapshots have median
endpoint-age bounds of 38--40\,ms for CoopFFT and the full-hop hybrid,
versus 8--10\,ms for native batch. That roughly 30\,ms difference matches
the schedule; it excludes repaint. Slower or stalled consumers skip some
published frames. No listening, interaction, or visual-response study was
performed, so acceptable display latency remains an application requirement.

The evidence has three main limits. First, both sessions were collected on
one machine, binary, and date, with residual operating-system activity. Their
ranges describe repeatability under those conditions, not portability or
rare-event probabilities. Second, the engine was driven by a synthetic release
schedule without a physical audio device or GUI rendering. Release misses
cannot be interpreted as audible dropouts. Third, the evaluation compares a
specific resumable radix-2 implementation with specific native adapters. It
does not test a background analysis worker, sliding-spectrum reuse, or native
sub-FFT leaves, and it does not establish an optimal granularity.

The implementation has corresponding boundaries. Credits are not equal-time
units, and their weights were tuned during earlier engineering on the same
machine. Lifecycle callbacks, UI work, other shared controls, and external
interruptions fall outside the per-sample accounting. Input retention and
mailbox ownership solve particular data-lifetime problems; they do not make
the entire plugin a hard real-time system. The result is a bounded schedule
for the ordinary analysis path, with measured rather than guaranteed
execution times.

These limits suggest a direct next experiment: compare batch, hybrid, and
fully distributed analysis under matched complete-module workloads on several
hosts and architectures, including demanding smoothing settings and actual
audio-device deadlines. Shorter completion intervals and native FFT leaves
could then be selected against explicit peak-cost and display-age targets.
The present evidence is sufficient to motivate that comparison without
assuming its outcome.
\section{Conclusion}
CoopFFT spreads spectral analysis across the audio processing loop by
saving traversal state and resuming on successive sample calls. Scheduling
windowing, magnitudes, smoothing, and output in the same way brings the
complete analysis under one schedule. A balanced integer quota completes
each analysis over a chosen hop and makes the added publication delay explicit.

The measured benefit is smaller processing bursts, with costs in overhead and
result age. Matched controls establish the placement effect; native controls
and Rack measurements show when it matters and when a hybrid is preferable.
For an analyzer with ample measured block headroom, batch execution
minimizes publication delay. When bursts consume that headroom, first test
whether scheduling the surrounding work suffices. A resumable FFT becomes
attractive when the native call itself remains too large and the display
can tolerate a hop of delay. Check the resulting block distribution and
aggregate cost under the intended host workload.

\pdfbookmark[1]{Availability}{availability}
\section*{Availability}
The \href{https://github.com/Arhythmetic-Units/Fourier/tree/1f8b03488f678725fb7085f7b96e2dd1abe35daf/docs/whitepaper/data/study-014}{study archive}
in the Fourier repository contains the measured source, process summaries,
configurations and checksums. To reproduce Tables~2--4 from
\code{evidence.json}, use zero-based indices in the order shown.
Table~\ref{tab:conference-baselines} uses Baselines 1, 4, 7, 10, 13, 16,
19, 22. Table~\ref{tab:conference-horizons} uses Granularity 36, 23, 22,
21, 31. Table~\ref{tab:conference-host} uses Host 2, 15, 28, 41, 54. The \href{https://github.com/Arhythmetic-Units/Fourier/tree/1f8b03488f678725fb7085f7b96e2dd1abe35daf/docs/latex/deprecated/whitepaper}{extended report}
provides supporting derivations.
\pdfbookmark[1]{Use of generative tools}{tools}
\section*{Use of generative tools}
OpenAI Codex assisted with manuscript revision, the block-bound proof,
plotting code and validation against the retained measurements. This
revision uses the original experimental records throughout.
\pdfbookmark[1]{References}{references}

\end{document}